\documentclass[%
reprint,
amsmath,amssymb,
aps,
pra,
]{revtex4-2}

\usepackage{graphicx}
\usepackage{dcolumn}
\usepackage{bm}

\usepackage{subfigure}
\usepackage{xcolor}
\usepackage[colorlinks,linkcolor=blue,anchorcolor=blue,urlcolor=blue,citecolor=blue]{hyperref}

\begin{document}

\preprint{APS/123-QED}

\title{High kinetic energy release in three-body fragmentation of CO$_{2}^{4+}$ mediated by \textcolor[rgb]{0.00,0.00,0.00}{a spectator Rydberg electron}}


\author{M. Zhang$^{1,4}$}
\author{S. C. Yan$^{2,4}$}
\email{yanshuncheng@impcas.ac.cn}
\author{C. Y. Tao$^{1,4}$}
\author{F. Li$^{3}$}
\author{X. L. Zhu$^{2,4}$}
\author{D. L. Guo$^{2,4}$}
\author{Y. Gao$^{2,4}$}
\author{D. M. Zhao$^{2,4}$}
\author{S. F. Zhang$^{2,4}$}
\email{zhangshf@impcas.ac.cn}
\author{X. W. Ma$^{2,4}$}
\email{x.ma@impcas.ac.cn}
\author{Y. X. Fu$^{1,4,}$}
\email{fuyuxi@opt.ac.cn}

\affiliation
{
$^{1}$State Key Laboratory of Ultrafast Optical Science and Technology, Xi’an Institute of Optics and Precision Mechanics, Chinese Academy of Sciences, Xi’an, 710119, China\\
$^{2}$Institute of Modern Physics, Chinese Academy of Sciences, Lanzhou, 730000, China\\
$^{3}$Research Center for Advanced Optics and Photoelectronic, Department of Physics, College of Science, Shantou University, Shantou, 515063, China\\
$^{4}$University of Chinese Academy of Sciences, Beijing 100049, China
}


\date{\today}

\begin{abstract}
The three-body fragmentation dynamics of CO$_2^{4+}$ induced by 56~keV/u Ne$^{4+}$ were investigated using a reaction microscope. Two different dissociation pathways, CO$_2^{4+}\rightarrow$ O$^{+}$ + C$^{2+}$ + O$^{+}$ [channel~(121)] and CO$_2^{4+}\rightarrow$ O$^{2+}$ + C$^{+}$ + O$^{+}$ [channel~(211)], were identified. Dalitz plots, Newton diagrams, and kinetic energy release (KER) analyses show that the (121) channel is dominated by concerted fragmentation, whereas the (211) channel contains both concerted and sequential pathways involving a metastable CO$^{2+}$ intermediate. A prominent feature of the measured KER spectra is a broad high-KER component extending to approximately 140~eV in both channels, substantially exceeding the range reported in most earlier studies. To account for this feature, we propose a \textcolor[rgb]{0.00,0.00,0.00}{Rydberg electron capture} scenario involving high-lying Rydberg states of (CO$_2^{4+}$)$^{\ast}$, described as a CO$_2^{5+}$ ionic core accompanied by a weakly bound spectator electron. The close agreement between the normalized high-KER distributions of CO$_2^{4+}$ and the relevant CO$_2^{5+}$ fragmentation channels measured under identical experimental conditions provides support for this interpretation. These findings highlight the role of highly excited precursor states and \textcolor[rgb]{0.00,0.00,0.00}{electron capture} in the fragmentation dynamics of multiply charged molecular ions.


\end{abstract}

\maketitle


\section{\label{sec:level1}INTRODUCTION}
The fragmentation dynamics of polyatomic molecules have attracted considerable attention over the past few decades, driven by their fundamental importance in diverse fields such as controlled chemical reactions~\cite{doi:10.1021/acs.jpclett.3c02584}, planetary atmospheric chemistry~\cite{doi:10.1126/science.1257156}, plasma physics~\cite{https://doi.org/10.1002/ctpp.201000090}, and radiation damage~\cite{annurev:/content/journals/10.1146/annurev-physchem-040513-103605}. When bound electrons of polyatomic molecules are excited or ionized by extreme ultraviolet photons, intense laser fields, highly charged ions (HCIs), or energetic electrons, the targets undergo fragmentation into at least two fragments~\cite{PhysRevLett.107.043002,doi:10.1021/acs.jpclett.0c00599,PhysRevLett.133.193002,PhysRevLett.131.253001}. Advanced multi-coincidence momentum imaging techniques~\cite{DORNER200095,Ullrich2003}, such as the reaction microscope (ReMi) and cold target recoil ion momentum spectroscopy (COLTRIMS), enable kinematically complete measurements by reconstructing the momentum vectors of coincident particles. These techniques allow fragmentation dynamics to be investigated with high precision, providing detailed insight into ionization and fragmentation mechanisms.

As a simple linear triatomic molecule and a significant component of interstellar and planetary atmospheres, CO$_{2}$ serves as an ideal prototype for investigating multi-body fragmentation processes\textcolor[rgb]{0.00,0.00,0.00}{~\cite{PhysRevLett.104.103201,PhysRevLett.110.103601,PhysRevA.91.052711,PhysRevA.94.032708,doi:10.1021/acs.jpclett.2c01908,PhysRevA.105.012801}} and planetary atmospheric escape~\cite{doi:10.1126/science.259.5097.915,atmos7090112}. Consequently, a vast body of theoretical and experimental work has been dedicated to the fragmentation of CO$_{2}$. To date, however, most of these investigations have concentrated on the two-body/three-body dissociation processes of CO$_{2}^{q+}$ ($q=2, 3$). In contrast, research on the three-body dissociation dynamics of CO$_{2}^{q+}$ with higher charge states ($q \geqslant$ 4) remains relatively scarce.

For the fragmentation dynamics of CO$_{2}^{q+}$ ($3\leqslant q\leqslant7$) in intense laser fields, Brichta \textit{et al.} elucidated that the geometric deformation and specific features of the kinetic energy distributions were attributed to the presence of excited states in the fragment ions~\cite{Brichta_2007}. \textcolor[rgb]{0.00,0.00,0.00}{Bocharova \textit{et al.} investigated the charge-resonance-enhanced ionization (CREI) of CO$_{2}$ by varying the pulse duration~\cite{PhysRevLett.107.063201}. They found that the critical time scale is 100 fs for charge states of 4+ and higher.} Furthermore, Wu \textit{et al.} identified the three-body dissociation dynamics for each fragmentation channel of CO$_{2}^{q+}$ ($q=3\text{--}6$) and reconstructed the bond angle distributions using a Coulomb potential approximation~\cite{10.1063/1.4916045}. More recently, Zhang \textit{et al.} identified the three-body fragmentation channels of CO$_{2}^{q+}$ ($3\leqslant q\leqslant7$) utilizing the charge-encoded multi-photoion coincidence (cMUPICO) method, wherein the corresponding Newton diagrams, momentum correlation spectra, and kinetic energy release (KER) distributions of CO$_{2}^{5+}$ and CO$_{2}^{6+}$ were presented~\cite{10.1063/5.0085539}.

In the regime of collision-induced dissociation by HCIs or energetic electrons, Siegmann \textit{et al.} studied the KER distributions and angular correlation spectra for various dissociation channels of CO$_{2}^{q+}$ ($3\leqslant q\leqslant6$), generated by 5.9~MeV/u swift Xe$^{18+}$ and Xe$^{43+}$ projectiles. While the simple Coulomb explosion model successfully accounted for the angular spectra, it proved insufficient for reproducing the measured KER distributions, as the detailed electronic structures of the intermediate highly charged CO$_{2}^{q+}$ states were not considered~\cite{Siegmann2002}. Using 1~MeV Ar$^{8+}$ ions, Khan \textit{et al.} explored the fragmentation dynamics of CO$_{2}^{q+}$ ($q=4, 5$) across different energy-deposition regions and observed that the molecular geometry tends to deform as the charge state of the CO$_{2}^{q+}$ parent ion increases, whereas the energy of the intermediate CO$^{2+}$ state remains nearly constant~\cite{PhysRevA.92.030701}. \textcolor[rgb]{0.00,0.00,0.00}{This is the signature of sequential fragmentation through metastable CO$^{2+}$. Sequential fragmentation has also been observed in three-body fragmentation of CO$_{2}^{q+}$ ($q \geqslant$ 3)~\cite{PhysRevLett.104.103201,PhysRevLett.110.103601,PhysRevA.91.052711,PhysRevA.94.032708,PhysRevA.105.012801,10.1063/1.4916045,PhysRevA.92.030701,PhysRevA.103.032821}}. Srivastav \textit{et al.} investigated the fragmentation dynamics of CO$_{2}^{4+}$ induced by 96~keV Ar$^{q+}$ projectiles ($8\leqslant q\leqslant14$). \textcolor[rgb]{0.00,0.00,0.00}{By comparing calculated KER values with experimental distributions, they determined the relative populations of various electronic states for the dissociation channels CO$_2^{4+}\rightarrow$ O$^{+}$ + C$^{2+}$ + O$^{+}$ and CO$_2^{4+}\rightarrow$ O$^{2+}$ + C$^{+}$ + O$^{+}$, and found that these probabilities depend on the projectile charge state~\cite{PhysRevA.103.032821}.} Wang \textit{et al.} investigated the fragmentation dynamics and KER distributions of CO$_{2}^{4+}$ in a 500~eV electron-impact experiment and reconstructed the bond angles and bond lengths of CO$_{2}^{4+}$ prior to fragmentation based on the Coulomb explosion model~\cite{PhysRevA.92.062713}. Apart from Siegmann \textit{et al.}'s 5.9~MeV/u Xe$^{43+}$ measurements~\cite{Siegmann2002}, most earlier studies report CO$_{2}^{4+}$ KER distributions largely confined below 100~eV~\cite{Brichta_2007,PhysRevA.92.030701,PhysRevA.92.062713,PhysRevA.103.032821}.



Despite these significant advancements, the fragmentation dynamics of highly charged CO$_{2}^{4+}$ remain complex, as the interplay between electronic-state populations and nuclear motion depends on the projectile species and collision velocity. In the intermediate-velocity regime, diverse collision pathways, including direct ionization, electron capture, and transfer ionization, can contribute to the collision dynamics. \textcolor[rgb]{0.00,0.00,0.00}{Consequently, the nuclear dynamics proceeds on numerous potential energy surfaces (PESs), with highly excited states being populated, leading to fragmentation with significantly larger KER values.} In this work, we investigate the three-body fragmentation dynamics of CO$_2^{4+}$ induced by 56~keV/u Ne$^{4+}$ impact using a ReMi. We identify two three-body fragmentation channels: CO$_2^{4+}\rightarrow$ O$^{+}$ + C$^{2+}$ + O$^{+}$ and CO$_2^{4+}\rightarrow$ O$^{2+}$ + C$^{+}$ + O$^{+}$. By combining Dalitz plots, Newton diagrams, and KER spectra, we characterize the dissociation mechanisms in this intermediate-velocity regime and explore the origin of the pronounced high-KER component in both channels.

\section{\label{sec:level2}EXPERIMENTAL METHOD}
The experiment was performed using the reaction microscope installed on the 320-kV platform for multidisciplinary research with highly charged ions at the Institute of Modern Physics, Chinese Academy of Sciences, Lanzhou~\cite{PhysRevA.83.052707}. Ne$^{4+}$ ions were produced in an electron-cyclotron-resonance (ECR) ion source and accelerated to 56~keV/u. After collimation and purification with electrostatic deflectors, the ion beam intersected a cold supersonic CO$_{2}$ target jet in the center of the interaction chamber. The jet was operated with a stagnation pressure of 4~bar through a 30-$\mu$m nozzle.

All charged fragments created in the collision were accelerated toward a position-sensitive detector (PSD) by a uniform electric field of approximately 238~V/cm. The spectrometer, consisting of an acceleration region and a field-free drift region, satisfies the Wiley--McLaren space-focusing condition~\cite{10.1063/1.1715212}, allowing reconstruction of the fragment momenta from the recorded time-of-flight (TOF) and hit positions. \textcolor[rgb]{0.00,0.00,0.00}{This extraction field ensures $4\pi$ sr collection of singly charged fragment ions with transverse kinetic energies up to about 16.1~eV.} Downstream of the interaction region, an electric deflector separated the unscattered primary beam, which was monitored by a Faraday cup, from the scattered projectiles detected by a second PSD. The data-acquisition trigger was generated by a coincidence between the timing signals from the fragment-ion detector and the scattered-projectile detector. \textcolor[rgb]{0.00,0.00,0.00}{The coincidence time window was set to 7.8 $\mu$s to collect the fragment ions produced in the experiment.}

Kinematically complete three-body events were selected by triple-coincidence detection of the emitted ions. The total kinetic energy release (KER) for each event was obtained as the sum of the center-of-mass kinetic energies of the three fragments. \textcolor[rgb]{0.00,0.00,0.00}{With a time resolution of about 1~ns, a position resolution of about 0.1~mm, and all other contributions included in the error propagation, the uncertainty in the KER is about 2.0~eV at a KER of 63.0~eV.} The same measurement simultaneously recorded fragmentation channels of higher charge states, including CO$_2^{5+}$, thereby enabling a direct comparison of high-KER distributions between CO$_2^{4+}$ and CO$_2^{5+}$ under identical experimental conditions. Offline analysis was performed to reconstruct the fragment momentum vectors and to generate the TOF coincidence maps, Dalitz plots, Newton diagrams, and KER spectra presented below.

\section{\label{sec:level3}RESULTS AND DISCUSSION}
\begin{figure}[htbp]
\centering
\subfigure{\label{fig:fig1a}}
\subfigure{\label{fig:fig1b}}
\includegraphics[scale=0.35]{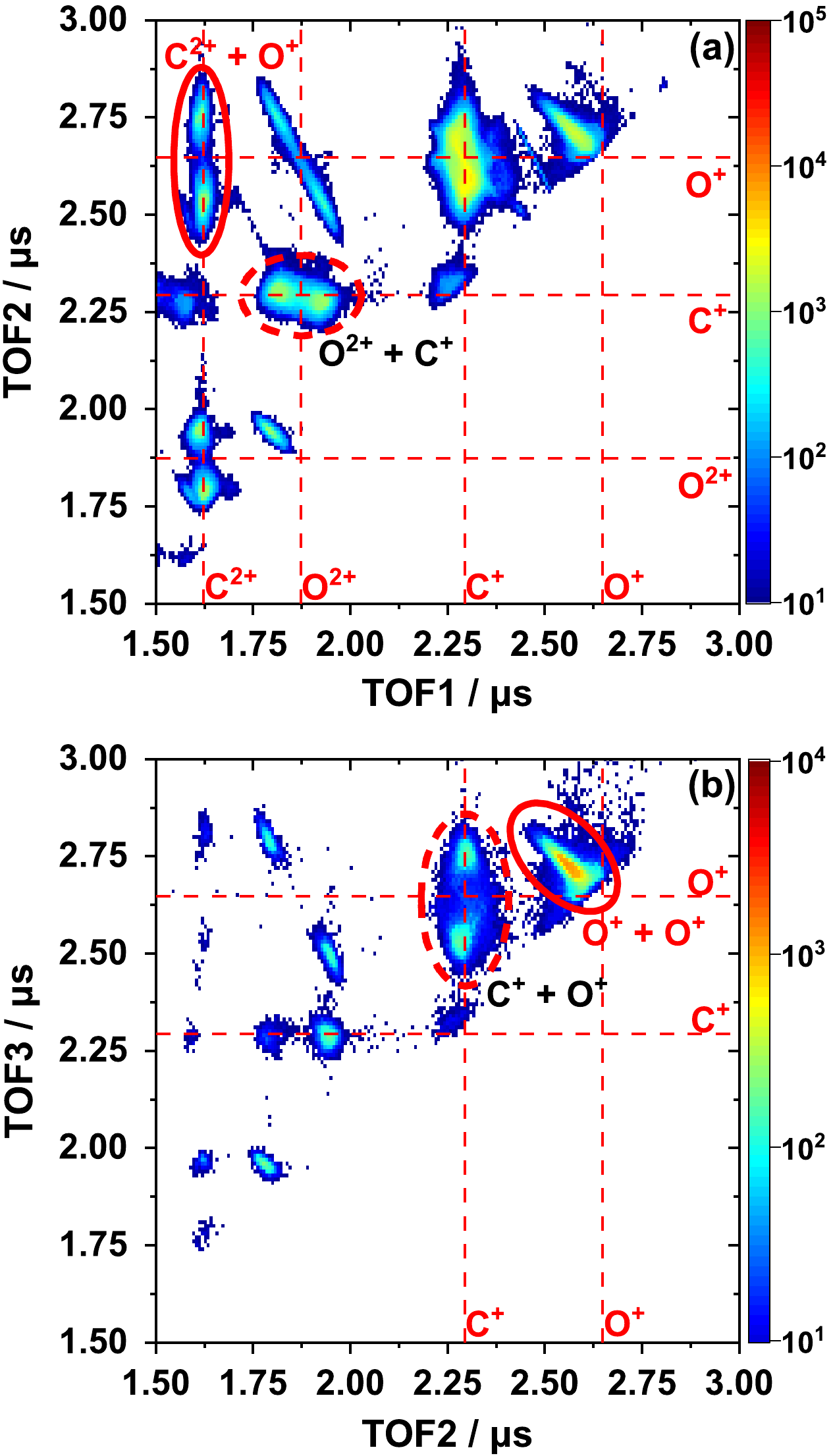}
\caption{\label{fig:fig1}Two-dimensional TOF coincidence spectra for three-body fragmentation of CO$_{2}^{4+}$. (a) Coincidence map of the first- and second-detected ions. (b) Coincidence map of the second- and third-detected ions. Solid and dashed ellipses indicate the gating regions used for the (121) and (211) channels, respectively.}
\end{figure}

Figure~\ref{fig:fig1} shows the two-dimensional (2D) TOF coincidence spectra derived from the fragmentation of CO$_{2}^{4+}$. By analyzing the 2D TOF coincidence maps, the complete three-body Coulomb explosion fragmentation channels of interest in our experiment are identified as follows:
\begin{equation}
\begin{aligned}
\mathrm{CO_{2}^{4+} \rightarrow O^{+} + C^{2+} + O^{+} \quad [channel \ (121)]}, \\
\mathrm{CO_{2}^{4+} \rightarrow O^{2+} + C^{+} + O^{+} \quad [channel \ (211)]},
\label{eq:eq1}
\end{aligned}
\end{equation}
where the solid and dashed ellipses indicate the coincidence gates employed to select events for the (121) and (211) channels, respectively. \textcolor[rgb]{0.00,0.00,0.00}{The detected relative branching ratio of channel (121) to channel (211) is 0.48 $\pm$ 0.01.}

\begin{figure}[htbp]
\centering
\subfigure{\label{fig:fig2a}}
\subfigure{\label{fig:fig2b}}
\subfigure{\label{fig:fig2c}}
\subfigure{\label{fig:fig2d}}
\subfigure{\label{fig:fig2e}}
\includegraphics[scale=0.30]{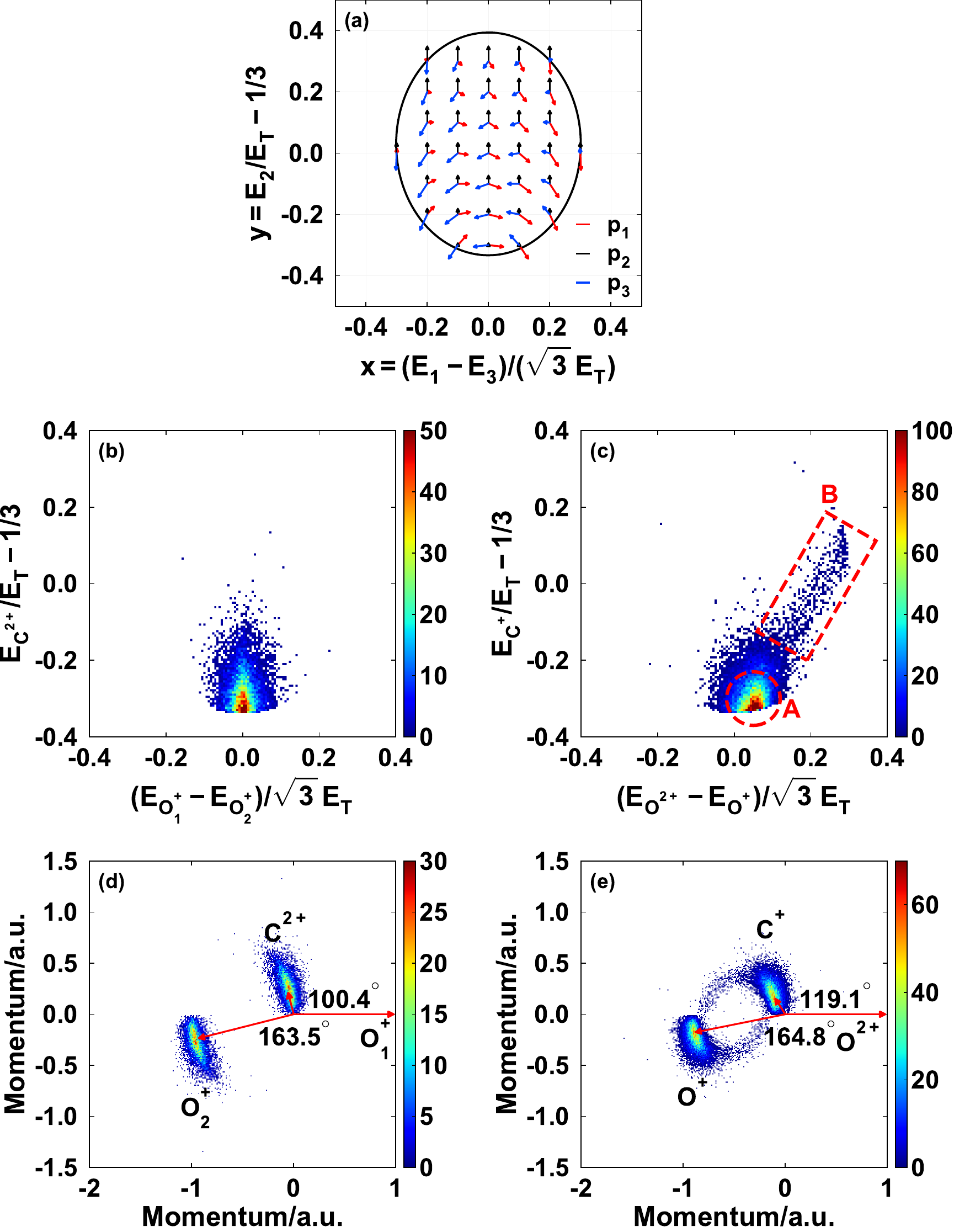}
\caption{\textcolor[rgb]{0.00,0.00,0.00}{\label{fig:fig2} (a) Schematic Dalitz plot with the geometries of the momentum vectors for specific points. (b) and (c) Dalitz plots for the (121) and (211) channels, respectively. (d) and (e) Newton diagrams for the (121) and (211) channels, respectively. Regions A and B in panel (c) mark the concerted and sequential components of the (211) channel, respectively.}}
\end{figure}

To characterize the three-body fragmentation dynamics, we employ Dalitz plots\textcolor[rgb]{0.00,0.00,0.00}{~\cite{Dalitz01101953,PhysRevLett.132.023001,article}} and Newton diagrams\textcolor[rgb]{0.00,0.00,0.00}{~\cite{Hsieh1997,HISHIKAWA2002245}} to visualize the partitioning of kinetic energy and momentum-magnitude among the fragment ions, as well as their angular correlations, thereby distinguishing concerted from sequential dissociation. The Dalitz coordinates are defined as
\begin{equation}
x = \frac{E_{1}-E_{3}}{\sqrt{3}E_{T}}, \qquad
y = \frac{E_{2}}{E_{T}}-\frac{1}{3},
\label{eq:eq2}
\end{equation}
where $E_i$ ($i = 1, 2, 3$) denote the center-of-mass kinetic energies of the three fragments. The indices correspond to O$^+$, C$^{2+}$, O$^+$ for the (121) channel and O$^{2+}$, C$^+$, O$^+$ for the (211) channel. $E_T = E_1 + E_2 + E_3$ is the total kinetic energy. \textcolor[rgb]{0.00,0.00,0.00}{In a Dalitz plot, each point corresponds to one momentum configuration of the three fragments, as illustrated in Fig.~\ref{fig:fig2a}. The length of each arrow is proportional to the momentum of the corresponding fragment,  and its direction represents the fragment's emission direction after dissociation.} In the Newton diagrams, the momentum vector of a chosen reference fragment is placed along the $x$ axis and normalized to unit magnitude (1~a.u.). The relative momentum vectors of the other two fragments are plotted in the upper and lower half-planes, respectively.

For the (121) channel \textcolor[rgb]{0.00,0.00,0.00}{[Figs.~\ref{fig:fig2b} and \ref{fig:fig2d}]}, the Dalitz plot is symmetric about $x=0$ and concentrated near $(0,-1/3)$, with additional intensity along the $y$ axis from bent dissociation geometries. The corresponding Newton diagram exhibits a double-islands structure, with C$^{2+}$ localized near the origin and the second O$^{+}$ distributed along a unit-radius arc in the lower half-plane (with the reference O$^{+}$ along the $x$ axis). These features are consistent with a concerted dissociation via simultaneous cleavage of both C=O bonds and nearly back-to-back emission of the two O$^+$ ions.

Conversely, for the (211) channel \textcolor[rgb]{0.00,0.00,0.00}{[Figs.~\ref{fig:fig2c} and~\ref{fig:fig2e}]}, the dominant intensity in region A at the bottom of the Dalitz plot indicates concerted fragmentation in which the O$^{2+}$ fragment carries most of the kinetic energy. A weaker wing in region B is consistent with sequential dissociation through a metastable CO$^{2+}$ intermediate: first O$^{2+}$ + CO$^{2+\ast}$, followed by CO$^{2+\ast} \rightarrow \mathrm{C^{+}+O^{+}}$. The faint circular feature in the Newton diagram is characteristic of the dissociation of a rotating metastable CO$^{2+\ast}$ intermediate with an approximately constant KER in the intermediate's rest frame. 

The distribution of the islands in the Newton diagrams \textcolor[rgb]{0.00,0.00,0.00}{[Fig.~\ref{fig:fig2d} and~\ref{fig:fig2e}]} reflects the momentum correlation angles (MCAs) between the fragment ions. The MCA between two fragment ions can be obtained from
\begin{equation}
\alpha = \arccos \left( \frac{\vec{p}_{1} \cdot \vec{p}_{2}}{|\vec{p}_{1}| |\vec{p}_{2}|} \right),
\label{eq:eq3}
\end{equation}
where $\vec{p}_{1}$ and $\vec{p}_{2}$ denote the momentum vectors of the respective fragments. \textcolor[rgb]{0.00,0.00,0.00}{For channel (121), the most probable MCAs are 163.5$^\circ$ $\pm$ 0.5$^\circ$ for the O$^+$--O$^+$ pair and 100.4$^\circ$ $\pm$ 2.0$^\circ$ for the C$^{2+}$--O$^+$ pairs. For channel (211), the corresponding values are 164.8$^\circ$ $\pm$ 1.5$^\circ$ for the O$^{2+}$--O$^+$ pair and 119.1$^\circ$ $\pm$ 1.5$^\circ$ for the O$^{2+}$--C$^+$ pairs.} These MCA values are in good agreement with those reported in Ref.~\cite{PhysRevA.92.062713}.


\begin{figure}[htbp]
\centering
\subfigure{\label{fig:fig3a}}
\subfigure{\label{fig:fig3b}}
\includegraphics[scale=0.35]{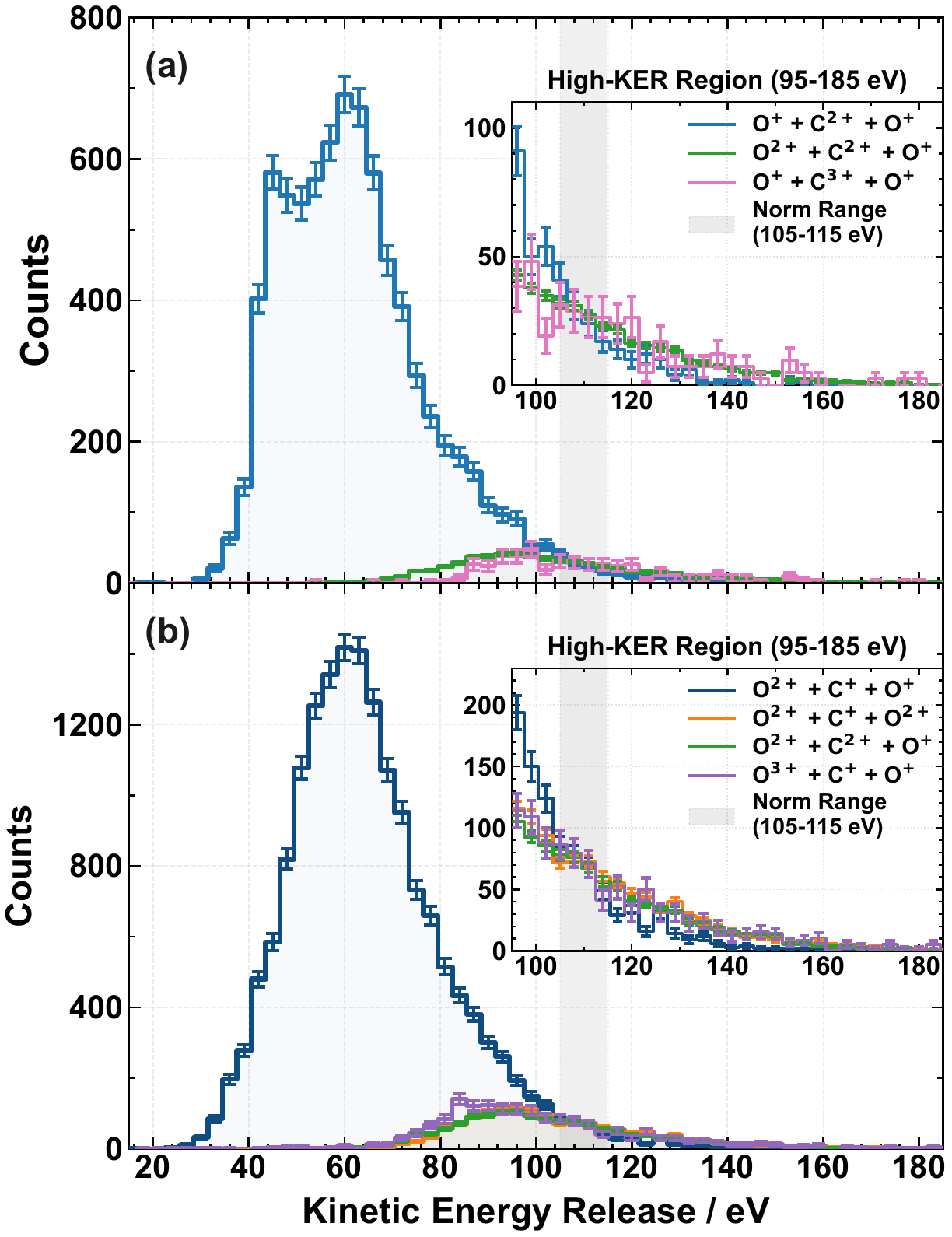}
\caption{\label{fig:fig3} Total KER distributions for (a) CO$_{2}^{4+} \rightarrow \mathrm{O}^{+} + \mathrm{C}^{2+} + \mathrm{O}^{+}$ and (b) CO$_{2}^{4+} \rightarrow \mathrm{O}^{2+} + \mathrm{C}^{+} + \mathrm{O}^{+}$. The overlaid curves show the CO$_2^{5+}$ channels normalized to the corresponding CO$_2^{4+}$ distributions in the 105--115~eV range (see text). \textcolor[rgb]{0.00,0.00,0.00}{The error bars represent $1\sigma$ statistical uncertainties based on Poisson counting statistics ($\sqrt{N_i}$, where $N_i$ is the counts in the corresponding data point), scaled by the normalization factor applied to the corresponding distribution.}}
\end{figure}
Figure~\ref{fig:fig3} displays the total KER distributions of CO$_{2}^{4+}$. For channel (121) [Fig.~\ref{fig:fig3a}], two pronounced peaks appear at approximately 45 and 60~eV, followed by a broad distribution extending to about 140~eV. For channel (211) [Fig.~\ref{fig:fig3b}], a dominant peak appears near 60~eV, accompanied by a similarly extended high-KER component. Following Srivastav \emph{et al.}~\cite{PhysRevA.103.032821}, the peaks at 45 and 60~eV in channel (121) are attributed to the $^3\Delta$ and $^5\Pi$ states of CO$_2^{4+}$, respectively, while the main peak of channel (211) is likely associated with the $^7\Delta$ state.

\begin{figure*}[ht]
\centering
\subfigure{\label{fig:fig4a}}
\subfigure{\label{fig:fig4b}}
\subfigure{\label{fig:fig4c}}
\includegraphics[scale=0.35]{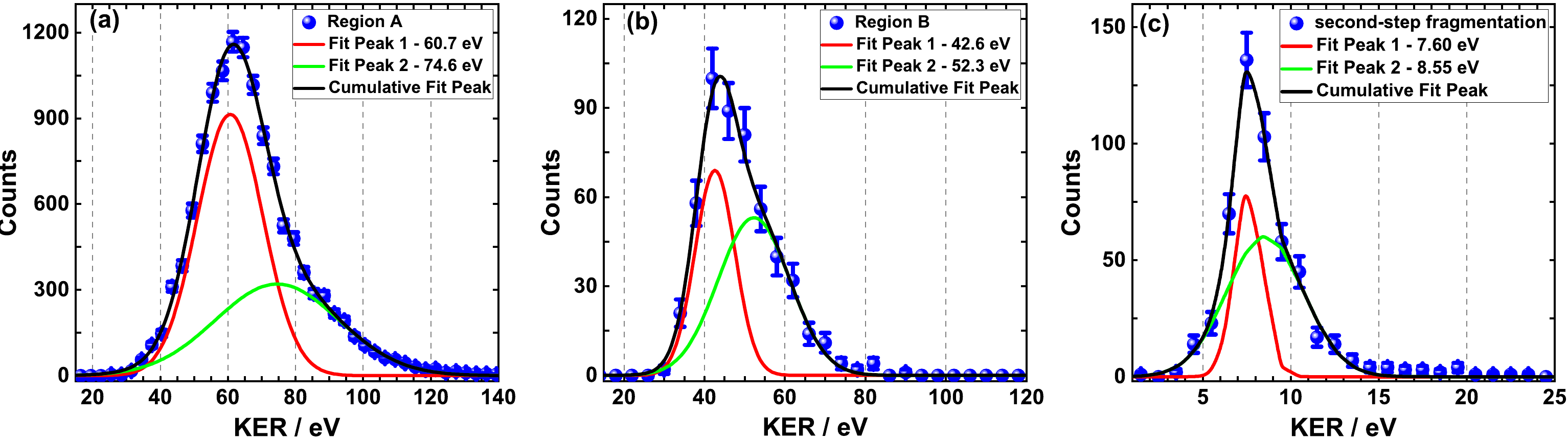}
\caption{\label{fig:fig4} KER distributions for the CO$_{2}^{4+} \rightarrow \mathrm{O}^{2+} + \mathrm{C}^{+} + \mathrm{O}^{+}$ channel. (a) Concerted dissociation within region A marked in \textcolor[rgb]{0.00,0.00,0.00}{Fig.~\ref{fig:fig2c}}, (b) Sequential dissociation within region B marked in \textcolor[rgb]{0.00,0.00,0.00}{Fig.~\ref{fig:fig2c}}, (c) Second step of sequential dissociation.}
\end{figure*}
To dissect the fragmentation pathways of channel (211), we further extract the KER distributions associated with concerted dissociation [region A], sequential dissociation [region B, marked in \textcolor[rgb]{0.00,0.00,0.00}{Fig.~\ref{fig:fig2c}}], and the second step of the sequential pathway, as shown in Fig.~\ref{fig:fig4}. The concerted component [Fig.~\ref{fig:fig4a}] ranges from 30~eV to 120~eV with a main peak at $\sim 60$~eV, which closely resembles the total (211) spectrum [Fig.~\ref{fig:fig3b}], consistent with concerted dissociation dominating this channel. The sequential component [Fig.~\ref{fig:fig4b}] extends from 30~eV to 80~eV, exhibiting a prominent peak and a broad shoulder at approximately 42~eV and 52~eV, respectively. The electronic states potentially contributing to this feature include the $^3\Delta$, $^5\Pi$, and $^7\Pi$ states, with the dominant contribution to the main peak being assigned to the $^5\Pi$ and $^7\Pi$ states. Figure~\ref{fig:fig4c} presents the KER distribution for the second-step fragmentation, which primarily arises from the subsequent dissociation of the metastable intermediate state, $\mathrm{CO}^{2+} \rightarrow \mathrm{C}^{+} + \mathrm{O}^{+}$. This KER spectrum spans a low-energy range from 2.5~eV to 15~eV, with a main peak centered at approximately 7.5~eV. Following Refs.~\cite{PhysRevLett.75.1058,Folkerts1997,Pandey4861665}, the candidate electronic states involved in this step are the $\mathrm{X}^3\Pi$, $^1\Sigma^+$, $^1\Pi$, $^3\Sigma^+$, and $2^1\Sigma^+$ states, where the main peak is highly likely dominated by the $^3\Sigma^+$ state.

Notably, both fragmentation channels exhibit an exceptionally broad KER distribution spanning from about 20~eV to 140~eV. These results differ markedly from previous measurements, including intense laser ionization (1~$\times$~10$^{15}$~W/cm$^{2}$)~\cite{Brichta_2007}, 500-eV electron-impact ionization~\cite{PhysRevA.92.062713}, 1-MeV Ar$^{8+}$ collisions~\cite{PhysRevA.92.030701}, and 96-keV Ar$^{q+}$ ($8 \le q \le 14$) collisions~\cite{PhysRevA.103.032821}, for which the reported KER distributions were largely confined below 100~eV. To our knowledge, only the 5.9-MeV Xe$^{43+}$ measurements of Siegmann \emph{et al.}~\cite{Siegmann2002} have previously reported comparably broad high-KER distributions in both fragmentation channels. In contrast, the present measurements show substantial yields extending beyond 100~eV in both (121) and (211) channels, forming a pronounced high-KER component. \textcolor[rgb]{0.00,0.00,0.00}{Relative to the total yield of each channel, this detected high-KER component amounts to about $3\%$.} The observed high-KER component suggests contributions from higher-lying electronic states or other fragmentation pathways associated with stronger Coulomb repulsion. 

The comparatively weak high-KER tail in most earlier studies may arise from differences in experimental acceptance and collision dynamics. In particular, limited detection efficiency for energetic fragments with large transverse momenta, together with reduced population of highly excited precursor states under lower-energy collision conditions or smaller excitation cross sections, could suppress contributions from the high-KER region.

\begin{figure*}[htbp]
\centering
\subfigure{\label{fig:fig5a}}
\subfigure{\label{fig:fig5b}}
\subfigure{\label{fig:fig5c}}
\includegraphics[scale=0.50]{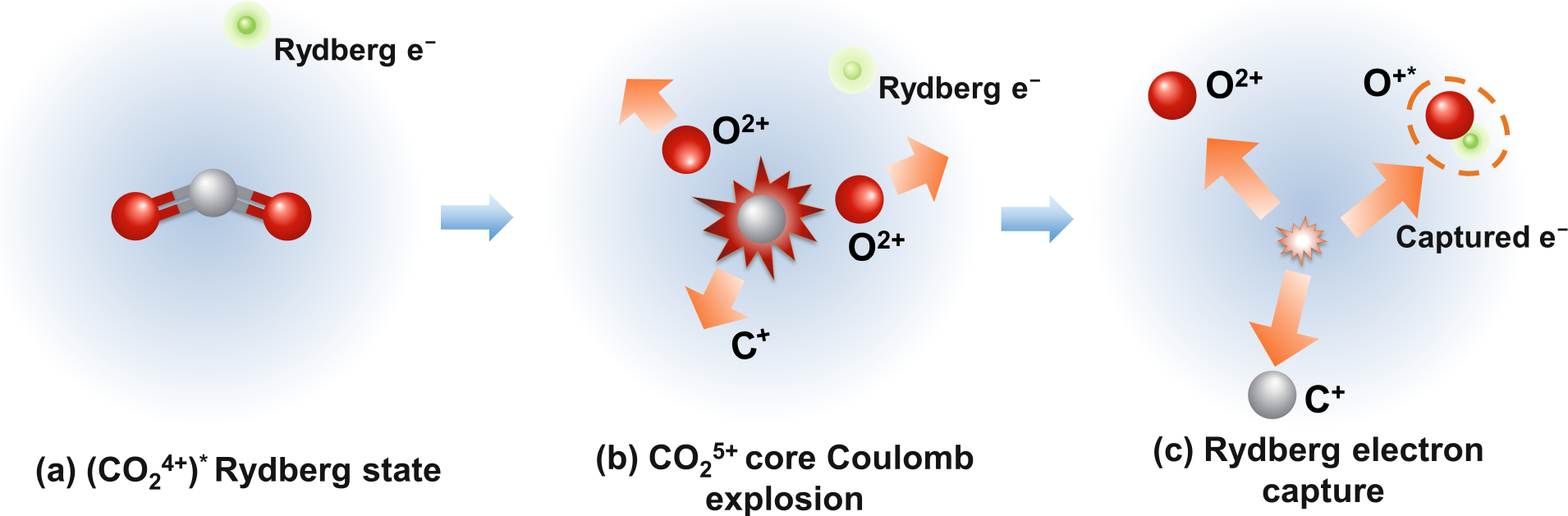}
\caption{\label{fig:fig5} \textcolor[rgb]{0.00,0.00,0.00}{Schematic of Rydberg electron capture, taking the $\mathrm{CO}_{2}^{4+}$ (211) channel and its assigned $\mathrm{CO}_{2}^{5+}$ (212) channel as representative examples. (a) The precursor $(\mathrm{CO}_{2}^{4+})^{*}$ consists of a CO$_{2}^{5+}$ core and a Rydberg electron. (b) Coulomb explosion of CO$_{2}^{5+}$ core into $\mathrm{O}^{2+}+\mathrm{C}^{+}+\mathrm{O}^{2+}$ fixes the KER. (c) Capture of the Rydberg electron by one $\mathrm{O}^{2+}$ gives the detected channel (211). The same sequence applies to the other pathways in Eq.~\eqref{eq:eq4}.}}
\end{figure*}
To elucidate this high-KER feature, we propose a plausible mechanism involving high-lying Rydberg states, denoted as (CO$_2^{4+}$)$^{\ast}$, consisting of a CO$_2^{5+}$ ionic core and a weakly bound spectator electron (\textcolor[rgb]{0.00,0.00,0.00}{as shown in Fig.~\ref{fig:fig5}}). Within this picture, fragmentation may proceed through Coulomb explosion of the CO$_2^{5+}$ core, followed by delayed \textcolor[rgb]{0.00,0.00,0.00}{electron capture}. At small internuclear separations, the Coulomb repulsion within the CO$_2^{5+}$ core is expected to drive rapid three-body fragmentation, so that the fragments acquire a KER characteristic of a CO$_2^{5+}$ precursor. As the fragments separate, the interaction between the spectator Rydberg electron and the ionic core gradually weakens, and the \textcolor[rgb]{0.00,0.00,0.00}{electron may be captured} by one of the highly charged fragments. Since \textcolor[rgb]{0.00,0.00,0.00}{electron capture} is assumed to occur after the Coulomb-driven fragmentation and primarily modifies the final charge states, the resulting fragment charge states become consistent with those from conventional CO$_2^{4+}$ dissociation [Eq.~\eqref{eq:eq1}], while the KER retains the signature of the CO$_2^{5+}$ precursor.
This mechanism shares similarities with frustrated tunneling ionization (FTI)~\cite{PhysRevLett.102.113002,PhysRevLett.107.043003,McKenna_2012,PhysRevA.88.065401,PhysRevA.92.023417,PhysRevLett.119.253202} and laser-induced dissociative recombination (LIDR)~\cite{PhysRevResearch.1.033152}, both of which have been widely observed in strong-field ionization experiments. In those investigations, tunnel-ionized electrons fail to escape to the continuum and are subsequently recaptured by atomic ions~\cite{PhysRevA.88.065401} or highly charged fragments~\cite{PhysRevLett.107.043003} during the dissociative ionization process. This electron recapture process can significantly modify the KER distribution and the emission geometry of fragment ions during the dissociation dynamics~\cite{PhysRevA.92.023417}.


Previous studies have shown that Rydberg electrons are preferentially captured by highly charged fragments~\cite{PhysRevLett.107.043003}. Within the proposed \textcolor[rgb]{0.00,0.00,0.00}{Rydberg electron capture} scenario, this behavior provides a basis for relating the observed CO$_2^{4+}$ fragmentation channels to specific CO$_2^{5+}$ core fragmentation pathways. For the (121) channel, the high-KER component is expected to receive contributions from the CO$_2^{5+}\rightarrow \mathrm{O^{2+}+C^{2+}+O^{+}}$ [channel~(221)] and CO$_2^{5+}\rightarrow \mathrm{O^{+}+C^{3+}+O^{+}}$ [channel~(131)] channels, through electron capture by the O$^{2+}$ and C$^{3+}$ fragments, respectively. For the (211) channel, the high-KER component may likewise be associated with the CO$_2^{5+}$ channels (212), (221), and (311), through electron capture by the O$^{2+}$, C$^{2+}$, and O$^{3+}$ fragments, respectively. The corresponding pathways are summarized in Eq.~\eqref{eq:eq4}:
\begin{widetext}
\begin{equation}
\begin{aligned}
\mathrm{(CO_{2}^{4+})^{\ast}} 
& \xrightarrow{\text{fragmentation}} \left[\mathrm{O^{2+} + C^{+} + O^{2+}}~\text{channel (212)} \right]_{\text{core}} + e^{-}_{\text{Ryd}} 
 & \xrightarrow{\text{Capture}} \mathrm{O^{2+} + C^{+} + O^{+\ast}} & \text{[channel (211)]} \\
& \xrightarrow{\text{fragmentation}} \left[\mathrm{O^{2+} + C^{2+} + O^{+}}~\text{channel (221)} \right]_{\text{core}} + e^{-}_{\text{Ryd}} 
 & \xrightarrow{\text{Capture}} \mathrm{O^{2+} + C^{+\ast} + O^{+}} & \text{[channel (211)]} \\ 
& &\xrightarrow{\text{Capture}} \mathrm{O^{+\ast} + C^{2+} + O^{+}} & \text{[channel (121)]} \\
& \xrightarrow{\text{fragmentation}} \left[\mathrm{O^{3+} + C^{+} + O^{+}}~~\text{channel (311)} \right]_{\text{core}} + e^{-}_{\text{Ryd}} 
 & \xrightarrow{\text{Capture}} \mathrm{O^{2+\ast} + C^{+} + O^{+}} & \text{[channel (211)]} \\
& \xrightarrow{\text{fragmentation}} \left[\mathrm{O^{+} + C^{3+} + O^{+}}~~\text{channel (131)} \right]_{\text{core}} + e^{-}_{\text{Ryd}} 
 & \xrightarrow{\text{Capture}} \mathrm{O^{+} + C^{2+\ast} + O^{+}} & \text{[channel (121)]}
\end{aligned}
\label{eq:eq4}                    
\end{equation}
\end{widetext}

To test the proposed assignment of CO$_2^{5+}$ core channels to the observed CO$_2^{4+}$ fragmentation patterns, we analyzed the three-body channels of CO$_2^{5+}$ measured in the same experiment. For channel (121), the measured KER distributions of the (221) and (131) channels were normalized to that of the (121) channel of CO$_2^{4+}$ in the interval 105--115~eV. The interval 105--115~eV was chosen for normalization because it lies within the high-KER region, provides sufficient event statistics in both channels, and is well separated from the dominant low-KER peaks. In Fig.~\ref{fig:fig3a}, the normalized CO$_2^{5+}$ profiles exhibit closely matching shapes to the CO$_2^{4+}$ distribution throughout the high-KER region. An analogous comparison was performed for channel (211) using the (212), (221), and (311) channels of CO$_2^{5+}$, normalized to the (211) channel of CO$_2^{4+}$ over the same interval. In Fig.~\ref{fig:fig3b}, all three normalized distributions overlap closely with the CO$_2^{4+}$ spectrum in the high-KER region. 

\begin{figure}[htbp]
\centering
\subfigure{\label{fig:fig6a}}
\subfigure{\label{fig:fig6b}}
\subfigure{\label{fig:fig6c}}

\subfigure{\label{fig:fig6d}}
\subfigure{\label{fig:fig6e}}
\subfigure{\label{fig:fig6f}}

\subfigure{\label{fig:fig6g}}
\subfigure{\label{fig:fig6h}}
\subfigure{\label{fig:fig6i}}
\includegraphics[scale=0.35]{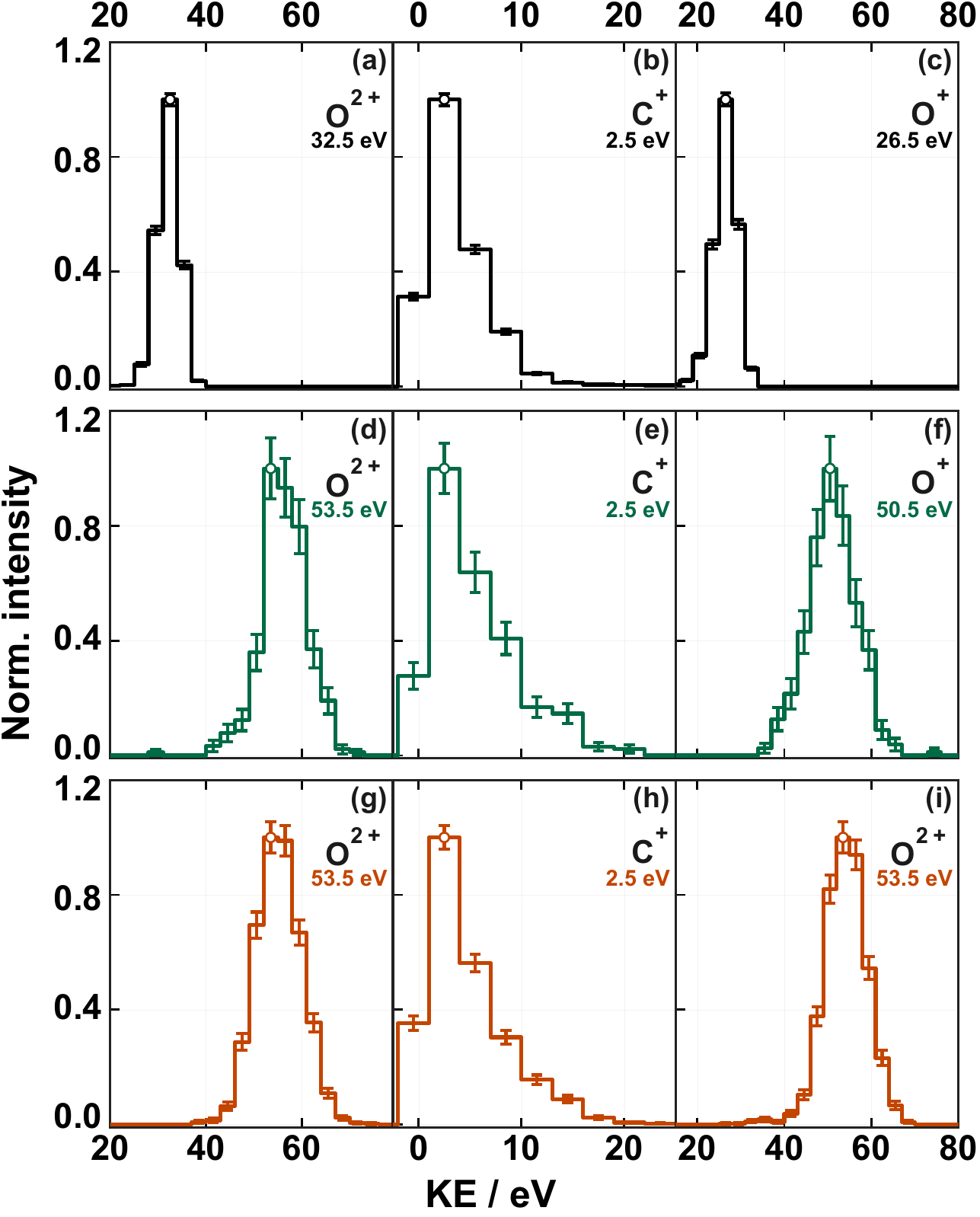}
\caption{\label{fig:fig6} Fragment kinetic-energy distributions for the CO$_2^{4+}$ (211) and CO$_2^{5+}$ (212) channels. (a)--(c)~CO$_2^{4+}$ (211), KER = 57--67~eV; (d)--(f)~CO$_2^{4+}$ (211), KER = 105--125~eV; (g)--(i)~CO$_2^{5+}$ (212), KER = 105--125~eV. The columns represent the left oxygen, carbon, and right oxygen fragments, respectively.}
\end{figure}
Furthermore, we analyze the fragment kinetic-energy (KE) distributions within selected KER intervals, taking the CO$_2^{4+}$ (211) channel and its assigned CO$_2^{5+}$ (212) counterpart as representative examples (\textcolor[rgb]{0.00,0.00,0.00}{Fig.~\ref{fig:fig6}}). Across all measured intervals, the central C$^{+}$ fragment remains near 2.5~eV, while most of the released kinetic energy is carried by the oxygen fragments. In the low-KER interval (57--67~eV), the O$^{2+}$ and O$^{+}$ fragments of CO$_2^{4+}$ (211) exhibit peaks around 30~eV [\textcolor[rgb]{0.00,0.00,0.00}{Figs.~\ref{fig:fig6a} and~\ref{fig:fig6c}}]. In the high-KER interval (105--125~eV), these oxygen-fragment peaks shift upward to approximately 50--53~eV [\textcolor[rgb]{0.00,0.00,0.00}{Figs.~\ref{fig:fig6d} and~\ref{fig:fig6f}}] and closely match the energy partitioning of CO$_2^{5+}$ (212) in the same KER region [\textcolor[rgb]{0.00,0.00,0.00}{Figs.~\ref{fig:fig6g} and \ref{fig:fig6i}}], despite their different final oxygen charge states. This similarity indicates that the high-KER CO$_2^{4+}$ fragments retain the Coulomb-explosion energy sharing of a CO$_2^{5+}$-like precursor, while subsequent \textcolor[rgb]{0.00,0.00,0.00}{Rydberg electron capture} [Eq.~\eqref{eq:eq4}] primarily modifies the final charge state without significantly altering the fragment kinetic energies acquired during the Coulomb explosion. Similar low-to-high KER oxygen-peak shifts and CO$_2^{5+}$-like energy partitioning are observed for the other mapped pairs, including CO$_2^{4+}$ (121) with CO$_2^{5+}$ (221) and (131). Together with the normalized total-KER distributions in Fig.~\ref{fig:fig3}, these results provide evidence that the high-KER component of CO$_2^{4+}$ is linked to a fragmentation pathway involving a transient CO$_2^{5+}$-like precursor followed by \textcolor[rgb]{0.00,0.00,0.00}{Rydberg electron capture}, as described in Eq.~\eqref{eq:eq4}.

\section{\label{sec:level4}CONCLUSION}
In summary, the three-body fragmentation dynamics of CO$_2^{4+}$ following 56~keV/u Ne$^{4+}$ impact have been investigated. Through the analysis of 2D TOF coincidence maps, Dalitz plots, Newton diagrams, and KER spectra, two fragmentation pathways and their underlying dissociation mechanisms were identified. The (121) channel follows a concerted fragmentation, whereas the (211) channel exhibits both concerted and sequential dissociation involving a metastable CO$^{2+}$ intermediate.

A notable result of the present work is the observation of a broad high-KER component extending to approximately 140~eV in both channels, substantially beyond the range reported in most earlier studies. To explain this feature, we propose a \textcolor[rgb]{0.00,0.00,0.00}{Rydberg electron capture} scenario involving high-lying Rydberg states of (CO$_2^{4+}$)$^{\ast}$, consisting of a CO$_2^{5+}$ ionic core and a spectator electron. The close correspondence between the normalized high-KER distributions of CO$_2^{4+}$ and the relevant CO$_2^{5+}$ fragmentation channels measured in the same experiment provides support for this interpretation.

These findings highlight the role of highly excited precursor states and \textcolor[rgb]{0.00,0.00,0.00}{electron capture} in the fragmentation dynamics of multiply charged molecular ions. The present work provides new insight into the interplay between Coulomb-driven fragmentation and electronic-state evolution in HCI--molecule collisions and motivates further experimental and theoretical studies of Rydberg-state-mediated fragmentation dynamics.

\begin{acknowledgments}
The work was jointly supported by the National Key Research and Development Program of China (No.2022YFA1602500); the National Natural Science Foundation of China (No.12104497, 12474288); the Young Scientist Basic Research Program of Chinese Academy of Sciences (No.YSBR-091); the Shaanxi Provincial Innovation Support Program (No.2025KJ-JKRC-18); the Natural Science Basic Research Program of Shaanxi Province (No.2024JC-DXWT-03, \textcolor[rgb]{0.00,0.00,0.00}{2026JC-YBMS-0021}); the Photon Initiative of XIOPM, CAS (No.XIOPMGZJH001), the STU Scientific Research Initiation (No.NTF23011). Author M. Zhang thanks Prof. Dr. T. Yang, Assoc. Prof. Dr. M. M. Gong and PhD candidate D. Liu for helpful discussions. The authors acknowledge the staff of the 320-kV platform at the Institute of Modern Physics, Chinese Academy of Sciences, for technical support. The authors also thank the staff of the Heavy Ion Research Facility in Lanzhou (HIRFL) for support. 
\end{acknowledgments}


\bibliography{apssamp}

\end{document}